# Evolutionary structure prediction and first-principles study of missing binary compounds in the B–Te system

Xiaokuan Hao[1] and Vladimir L. Solozhenko[2,*]

[1] *Center for High Pressure Science, State Key Laboratory of Metastable Materials Science and Technology, Yanshan University, Qinhuangdao, Hebei 066004, China*

[2] *LSPM–CNRS, Université Sorbonne Paris Nord, 93430 Villetaneuse, France*

## Abstract

Boron-rich solids combine structural diversity with exceptional physical properties. In contrast to the lighter chalcogens, tellurium is not known to form crystalline binary compounds with boron. Here, we explore the B–Te system at pressures up to 35 GPa using variable-composition evolutionary structure searches accelerated by a machine-learning interatomic potential, followed by density functional theory calculations. We identify two low-enthalpy boron-rich tellurides built of $B_{12}$ icosahedra: rhombohedral ($R3m$) $B_{13}Te$ and orthorhombic ($Cmce$) $B_6Te$. Both have positive formation enthalpies over the entire pressure range studied, as small as 59 meV/atom for $B_{13}Te$ at ambient pressure. $B_6Te$ is dynamically unstable, whereas $B_{13}Te$ is dynamically stable and satisfies the mechanical stability criteria over the entire range of 0–35 GPa, which makes it a candidate metastable phase. $B_{13}Te$ has a bulk modulus of 179 GPa and a Vickers hardness of ~36 GPa, which classifies it as a (super)hard material. Its stiffness and elastic anisotropy increase under compression. Unlike most known boron-rich compounds, $B_{13}Te$ is metallic, with boron-dominated electronic states at the Fermi level. Electron–phonon coupling calculations at ambient pressure yield a coupling constant $\lambda = 1.0$ and a superconducting transition temperature of 38–44 K for a Coulomb pseudopotential $\mu^* = 0.13–0.10$, comparable to that of $MgB_2$. The combination of high hardness and predicted superconductivity makes $B_{13}Te$ a promising candidate for a hard superconductor, and motivates experimental efforts to synthesize it.

## I. INTRODUCTION

Boron-rich solids constitute a unique class of materials whose structural complexity, extraordinary mechanical properties, and unusual electronic behavior arise from the ubiquitous $B_{12}$ icosahedral building blocks [1–4]. These icosahedral units, interconnected by interstitial atoms or direct covalent bonds, form rigid three-dimensional networks that give rise to exceptional hardness [2,5–12], high melting temperatures [4,13–22], and remarkable incompressibility [6,13,23–29].

[*] Corresponding author: vladimir.solozhenko@univ-paris13.fr

Among boron-rich chalcogenides, boron suboxide ($B_6O$) has long been the prototypical member, with its icosahedral framework and superhard character established over decades [30]. In contrast, the heavier chalcogen analogs remained unknown until very recently: orthorhombic $B_6S$ and $B_6Se$ were discovered in 2020 through a combination of high-pressure–high-temperature synthesis and *ab initio* evolutionary crystal structure prediction [31], while the high-pressure synthesis of α-rhombohedral-type $B_{12}S$ and $B_{12}Se$ was reported only in 2022 [32].

For tellurium, the next heavier chalcogen, no binary compounds with boron are known. The accepted B–Te phase diagram [33] is dominated by liquid immiscibility and terminal solid solutions of negligible breadth, with only metastable glassy alloys [34] and thin films accessible by co-sputtering from boron and tellurium targets [35]. The absence of B–Te compounds can be attributed to the large covalent radius of tellurium (1.38 Å, compared with 0.84 Å for boron) [36], which is unfavorable for the strong covalent networks characteristic of boron, and to the decreasing thermodynamic stability of boron chalcogenides down group 16. The persistent absence of binary compounds in the B–Te system not only highlights fundamental limits of chemical bonding between early *p*-block elements but also provides an important constraint for predictive thermodynamic modeling and materials design in boron-based chalcogenide systems.

The lack of experimentally known B–Te compounds does not, however, imply that such compounds cannot be obtained. Rather, it reflects the kinetic and thermodynamic challenges associated with synthesizing phases involving heavy, weakly electronegative chalcogen atoms at ambient conditions. High-pressure techniques have repeatedly proven capable of overcoming such barriers, stabilizing novel boron-rich compounds that are metastable or inaccessible at ambient pressure [26,31,32]. These precedents suggest that the B–Te system may host hitherto unknown compounds whose formation is facilitated by pressure and whose recovery is enabled by the kinetic robustness of the icosahedral framework.

Here, we employ evolutionary structure prediction combined with first-principles density functional theory calculations to systematically investigate the largely unexplored binary phase space of the B–Te system up to 35 GPa. Our investigation aims to identify thermodynamically stable and low-energy metastable B–Te compounds that are dynamically and mechanically stable and to elucidate their structures, bonding characteristics, and mechanical, electronic, and superconducting properties. By addressing this gap in the B–Te binary system, this work provides insight into the chemical bonding limits of early *p*-block elements and establishes a predictive framework for designing novel boron-rich chalcogenides.

## II. COMPUTATIONAL METHODS

Variable-composition evolutionary crystal structure searches in the 0–35 GPa range were performed using the USPEX (Universal Structure Predictor: Evolutionary Xtallography) code [37–40]. Structures with unit cells containing 6 to 28 atoms were explored. The pressure scan was performed in steps of 1–2 GPa. The initial population consisted of 200 generated structures, while subsequent generations contained 120 candidates. The structures in the first population were generated using random symmetry and random topology operators. In subsequent generations, the variation operators included heredity (50%), random topology (10%), random symmetry (10%), permutation (10%), atomic mutation (10%), and transmutation (10%). All generated structures were fully relaxed using the MatterSim-5m universal interatomic potential [41] until the forces fell below 1 meV/Å, with four consecutive relaxations per candidate ensuring adequate convergence of atomic positions and cell parameters. The evolutionary search was terminated after 60 generations or when the best structure remained unchanged for 30 consecutive generations, whichever came first. The final output consisted of all thermodynamically stable and low-energy metastable structures, ranked by enthalpy, along with their structural data in POSCAR format. The final structures were analyzed using the built-in USPEX utilities and visualized using VESTA [42] and STMng [43] software.

The low-enthalpy $B_{13}Te$ and $B_6Te$ structures obtained from the evolutionary search were further optimized within the framework of density functional theory (DFT) using the Vienna *ab initio* Simulation Package (VASP) [44]. The Perdew–Burke–Ernzerhof (PBE) generalized gradient approximation (GGA) [45] was chosen for the exchange–correlation functional. The projector augmented-wave (PAW) method [46] was employed, with $2s^22p^1$ and $5s^25p^4$ treated as the valence electron configurations of B and Te, respectively. The plane-wave energy cutoff was 700 eV for all the structures, and $k$-point meshes were increased until the enthalpies converged to within 1 meV/atom. To determine the dynamical stability of the predicted structures, phonon calculations were performed using the supercell approach as implemented in the PHONOPY code [47]. The electron–phonon coupling (EPC) calculations were carried out using density functional perturbation theory [48], as implemented in the QUANTUM ESPRESSO code [49]. Ultrasoft pseudopotentials were used with a kinetic energy cutoff of 70 Ry. For $R3m$ $B_{13}Te$, a $6 \times 6 \times 6$ $q$-point mesh and a $24 \times 24 \times 24$ $k$-point mesh were used in the EPC calculation. Methfessel–Paxton smearing was applied, with a width of 0.2 eV (first order) in the phonon calculations and 0.02 Ry in the EPC calculation. For elemental B and Te, structural relaxations with first-order Methfessel–Paxton smearing (0.2 eV) and with Gaussian smearing (0.03 eV) gave enthalpies differing by less than $10^{-4}$ eV/atom; the choice of smearing therefore has a negligible effect on the formation enthalpies. The average elastic moduli and their directional dependence were obtained from the calculated elastic constants using the ELATE software [50].

## III. RESULTS AND DISCUSSION

### A. Evolutionary structure prediction

To identify stable and metastable phases in the B–Te binary system, we performed variable-composition evolutionary structure searches using the USPEX code [37–40]. The MatterSim-5m universal interatomic potential [41], as implemented in USPEX, was employed to accelerate structural relaxation and the screening of low-enthalpy candidates during the evolutionary searches. The thermodynamic stability of the predicted phases was evaluated by constructing the convex hull of formation enthalpy as a function of the composition ratio $x = B/(Te+B)$ at each pressure. Figure 1 displays the formation enthalpy versus composition for all discovered structures at ambient pressure.

The convex hull (solid black line) connects the pure elements (B and Te), which serve as the reference states.

As shown in Fig. 1, our evolutionary search successfully reproduced the experimentally known ground-state structures, i.e., trigonal ($P3_121$) tellurium and α-rhombohedral ($R\text{-}3m$) boron. Among the structures obtained in the evolutionary search, two boron-rich tellurides, $B_{13}Te$ and $B_6Te$, exhibit low formation enthalpies, as highlighted by the red oval in Fig. 1. At ambient pressure, these phases lie slightly above the convex hull, with formation enthalpies of +0.028 eV/atom for both compositions, as obtained with the MatterSim-5m potential.

Crystallographic data for both predicted B–Te phases at ambient pressure are presented in Table I. The $B_{13}Te$ phase crystallizes in the rhombohedral space group $R3m$ (No. 160) with lattice parameters $a = b = 6.032$ Å and $c = 12.050$ Å [Fig. 2(a)]. The conventional hexagonal cell contains 42 atoms (39 B and 3 Te), corresponding to three formula units. The asymmetric unit comprises one Te site at $3a$ (Te1) and five B sites: one at $3a$ (B1) and four at $9b$ (B2, B5, B8, and B11). The $9b$ boron atoms form $B_{12}$ icosahedra with intra-icosahedral B–B distances ranging from 1.749 to 1.893 Å, consistent with strong covalent bonding. These $B_{12}$ icosahedra are interconnected by direct B2–B5 covalent bonds and by the $3a$ B1 atoms, each of which is bonded to three adjacent icosahedra. This dual linkage generates a rigid three-dimensional boron framework. The Te atoms occupy the $3a$ sites within the interstitial cavities, bonding to the boron network.

$B_6Te$ crystallizes in the orthorhombic space group $Cmce$ (No. 64) with lattice parameters $a = 6.237$ Å, $b = 12.483$ Å, and $c = 8.402$ Å [Fig. 2(b)]. The conventional unit cell contains eight formula units (48 B and 8 Te). The asymmetric unit consists of one Te site (Te1, $8f$) and four B sites: two at $16g$ (B1 and B9) and two at $8f$ (B17 and B21). The boron atoms assemble into $B_{12}$ icosahedra, which form distinct, extended layers stacked along the $b$ axis. The Te atoms reside exclusively in the interlayer spaces between these $B_{12}$ sheets and are bonded to the boron atoms of adjacent layers, acting as interlayer linkers that bridge and stabilize the stacked $B_{12}$ networks. This layered arrangement—comprising rigid $B_{12}$ icosahedral sheets connected by interstitial tellurium atoms—gives rise to the orthorhombic $Cmce$ symmetry and represents a structural motif characteristic of boron-rich chalcogenides.

Although $B_{13}Te$ and $B_6Te$ are thermodynamically metastable with respect to decomposition into elemental boron and tellurium, their low formation enthalpies at the MatterSim-5m level—only ~28 meV/atom above the hull—suggest that they may be accessible as metastable phases under appropriate synthesis conditions.

The relative stability of these phases across the investigated pressure range was then assessed at the DFT level.

## B. Formation enthalpies from DFT

Although the MatterSim-5m potential enabled rapid exploration of the configurational space, it is, as a machine-learning potential, not sufficiently accurate for the quantitative determination of formation enthalpies. For this reason, the $B_{13}Te$ and $B_6Te$ structures were re-relaxed and their energies recomputed using DFT. For boron, $\alpha$-$B_{12}$ (space group *R*-3*m*, No. 166) was used as the reference phase at 0–19 GPa and $\gamma$-$B_{28}$ (space group *Pnnm*, No. 58) at 20–35 GPa. For tellurium, the reference phases were $P3_121$ (No. 152) at 0–5 GPa, *C*2/*m* (No. 12) at 10-25 GPa, and *Im*-3*m* (No. 229) at 30-35 GPa.

The resulting formation enthalpies as a function of pressure are shown in Fig. 3. Both *R*3*m* $B_{13}Te$ and *Cmce* $B_6Te$ exhibit positive formation enthalpies relative to elemental boron and tellurium (each in its most stable form at the specified pressure) over the entire 0–35 GPa range. At ambient pressure, they amount to 0.0585 eV/atom for $B_{13}Te$ and 0.1496 eV/atom for $B_6Te$; at 35 GPa, they reach 0.1371 and 0.3540 eV/atom, respectively.

Although these pressure dependences indicate that the relative thermodynamic stability of $B_{13}Te$ and $B_6Te$ diminishes at higher pressures, this does not preclude their formation. The increasing thermodynamic driving force for decomposition may be offset by substantial kinetic barriers inherent to the strongly covalent $B_{12}$ icosahedral framework, which inhibit the atomic rearrangement required for decomposition. Consequently, high-pressure, high-temperature synthesis may provide a viable route to these boron-rich tellurides, with elevated temperatures overcoming barriers to formation and rapid quenching preserving the metastable phases.

## C. Dynamical stability

To assess the dynamical stability of the predicted phases, we calculated their phonon dispersion relations using the finite-displacement supercell approach. Figure 4 displays the phonon spectra for *R*3*m* $B_{13}Te$ at ambient pressure and 35 GPa. Along the high-symmetry path *Γ–A–H–K–Γ–M–L–H*, the phonon branches exhibit no imaginary frequencies at either pressure. Additional calculations at 30 GPa (not shown) also reveal no imaginary frequencies.

A detailed analysis of the phonon spectra reveals a clear separation between the low-frequency and high-frequency modes, characteristic of a stiff covalent framework containing heavy atoms. The three acoustic branches start from zero frequency at the $\Gamma$ point and disperse upward, reaching a maximum of approximately 5.5 THz. The optical branches are highly dispersive and span a broad frequency range. At ambient pressure, the highest optical phonon frequency reaches approximately 29 THz, reflecting the strong covalent B–B bonds within the $B_{12}$ icosahedra. Upon compression to 35 GPa, the phonon branches generally shift toward higher frequencies, with the highest optical phonon frequency increasing to nearly 35 THz, indicating pressure-induced lattice stiffening. The absence of imaginary phonon frequencies at ambient pressure, 30 GPa, and 35 GPa, together with the general shift of the phonon branches toward higher frequencies under compression, indicates that $B_{13}Te$ is dynamically stable over the entire studied pressure range of 0–35 GPa. Its dynamical stability, together with its relatively low formation enthalpy, suggests that $B_{13}Te$ may be synthesized as a metastable phase.

In contrast, imaginary phonon frequencies are observed in *Cmce* $B_6Te$ at ambient pressure, particularly near the *Y* point of the Brillouin zone [Fig. 5(a)]. Upon compression to 35 GPa, the imaginary modes near the $Y$ point become more pronounced [Fig. 5(b)], indicating that pressure further enhances the dynamical instability of $Cmce$ $B_6Te$. The ideal $Cmce$ structure may undergo a structural distortion (e.g., via soft-mode condensation) or require anharmonic stabilization to exist in a real material. For this reason, this phase was excluded from further consideration.

## D. Electronic structure and bonding

To elucidate the nature of the chemical bonding and electronic properties of $R3m$ $B_{13}Te$, we calculated the total valence charge density, electronic band structure, and density of states (DOS). Figures 6(a) and 6(b) display the charge density isosurfaces at 0 and 20 GPa, respectively, plotted using the same isosurface value of 0.12 $e/\text{bohr}^3$. The charge density is highly localized within the $B_{12}$ icosahedra and in the distinct inter-icosahedral regions connecting neighboring clusters. This pronounced accumulation of charge between boron atoms indicates strong, predominantly covalent B–B bonding that forms a rigid three-dimensional framework. With increasing pressure from 0 to 20 GPa, the electron density contours around neighboring atoms exhibit greater overlap, indicating enhanced orbital overlap and strengthening of the interatomic interactions.

The calculated electronic band structures and DOS for $B_{13}Te$ at ambient pressure, 20 GPa, and 35 GPa are shown in Fig. 7. At all three pressures, the band structure exhibits several bands crossing the Fermi level ($E_F$), indicating that the phase is metallic. This contrasts with most known icosahedral boron-rich solids, which are semiconductors [4,14]. The electronic states near the Fermi level are predominantly derived from boron orbitals, as evidenced by the projected DOS, whereas the Te contribution to the states at $E_F$ is minimal.

The total density of states at the Fermi level, $N(E_F)$, is calculated to be 5.83, 5.19, and 5.26 states/eV/f.u. at 0, 20, and 35 GPa, respectively. Upon compression from 0 to 20 GPa, $N(E_F)$ decreases, suggesting a pressure-induced broadening and redistribution of the electronic bands. As pressure is further increased to 35 GPa, $N(E_F)$ exhibits a slight increase. Despite these variations in the DOS at the Fermi level, $B_{13}Te$ retains its metallic character across the entire investigated pressure range of 0–35 GPa.

## E. Mechanical properties

To further characterize the mechanical stability and elastic properties of $B_{13}Te$, we calculated its elastic constants using the finite-strain method at 0, 20, and 35 GPa. The rhombohedral $R3m$ phase is characterized by six independent elastic constants: $C_{11}$, $C_{12}$, $C_{13}$, $C_{14}$, $C_{33}$, and $C_{44}$, with $C_{66} = (C_{11}-C_{12})/2$.

The calculated elastic constants (Table II) were evaluated against the Born–Huang mechanical stability criteria for rhombohedral crystals:

$$C_{11} - |C_{12}| > 0$$

$$C_{44} > 0$$

$$C_{33}(C_{11} + C_{12}) - 2C_{13}^2 > 0$$

$$C_{44}(C_{11} - C_{12}) - 2C_{14}^2 > 0$$

All these criteria are satisfied over the entire studied pressure range of 0–35 GPa, confirming the mechanical stability of $B_{13}Te$.

As pressure increases from 0 to 35 GPa, the principal elastic constants increase substantially, reflecting a significant stiffening of the covalent boron framework. For instance, $C_{11}$ rises from 453 GPa (0 GPa) to 577 GPa (20 GPa) and further to 662 GPa (35 GPa). Similarly, $C_{33}$ increases from 408 to 514 and 585 GPa, while $C_{44}$ increases from 179 to 205 and 219 GPa. The off-diagonal constants ($C_{12}$ and $C_{13}$) also increase monotonically, whereas the shear-coupling constant $C_{14}$ becomes more negative (from −29 to −47 GPa), indicating an increasing anisotropy in the shear response under compression.

The macroscopic elastic moduli obtained in the Voigt approximation are summarized in Table III for ambient pressure. At this pressure, the Voigt bulk modulus is $B_V$ = 192 GPa, the shear modulus is $G_V$ = 184 GPa, and Young's modulus is $E_V$ = 419 GPa, with a Poisson's ratio of $\nu_V$ = 0.137. At 35 GPa, these values increase to $B_V$ = 312 GPa, $G_V$ = 238 GPa, and $E_V$ = 568 GPa, while Poisson's ratio rises to $\nu_V$ = 0.196. The substantial increases in $B_V$ (by ~62%), $G_V$ (by ~29%), and $E_V$ (by ~36%) demonstrate a pronounced pressure-induced stiffening of the crystal. The increase in Poisson's ratio suggests a slight reduction in brittleness, possibly arising from pressure-induced delocalization of the valence electrons and enhanced interatomic interactions.

The elastic response of $B_{13}Te$ is anisotropic at all pressures. At ambient pressure, the Young's modulus ranges from $E_{min}$ = 369 GPa to $E_{max}$ = 471 GPa (anisotropy factor of 1.28), the shear modulus from $G_{min}$ = 157 GPa to $G_{max}$ = 217 GPa (factor of 1.38), and the linear compressibility from $\beta_{min}$ = 1.675 $TPa^{-1}$ to $\beta_{max}$ = 1.860 $TPa^{-1}$ (factor of 1.11). Poisson's ratio varies widely, from $\nu_{min}$ = 0.049 to $\nu_{max}$ = 0.234. At 35 GPa, the anisotropy becomes more pronounced. The Young's modulus ranges from $E_{min}$ = 471 GPa to $E_{max}$ = 660 GPa, yielding an increased anisotropy factor of 1.40 (up from 1.28 at 0 GPa). The shear modulus anisotropy factor increases from 1.38 to 1.55, with $G_{min}$ = 189 GPa and $G_{max}$ = 293 GPa. Linear compressibility ranges from $\beta_{min}$ = 1.026 $TPa^{-1}$ to $\beta_{max}$ = 1.162 $TPa^{-1}$ (factor of 1.13). Poisson's ratio spans an even wider range at 35 GPa, from $\nu_{min}$ = 0.068 to $\nu_{max}$ = 0.324. This enhanced anisotropy likely arises because compression preferentially stiffens the shorter, more covalent B–B bonds within and between the icosahedra, while the longer, weaker Te–B bonds are more compliant and deform more readily.

The Vickers hardness ($H_V$) and Knoop hardness ($H_K$) of $B_{13}Te$ were evaluated using several models [5,51–54] (see Table III). Among them, the thermodynamic model [5] is the most reliable for boron-rich solids with complex icosahedral frameworks; it yields $H_V$ = 36 GPa for $B_{13}Te$, which we adopt as the recommended value. This model reproduces the measured Vickers hardness of related boron-rich solids to within 3 GPa: 40 versus 41(2) GPa for $B_{13}N_2$ [9], 31 versus 32(3) GPa for $B_{12}S$ [10], 30 versus 33(2) GPa for $B_{12}Se$ [10], and 32 versus 31(2) GPa for $B_{12}As_2$ [11]. $B_{13}Te$ is thus predicted to be slightly harder than $B_{12}S$, $B_{12}Se$, and $B_{12}As_2$. For $B_{13}Te$, the other models give $H_V$ values of 32–37 GPa, in good agreement with this estimate, while the Knoop hardness is 26 GPa. The low fracture toughness ($K_{Ic}$ = 2.2 $MPa·m^{1/2}$) and low Poisson's ratio are consistent with the intrinsic brittleness of the rigid $B_{12}$ icosahedral network.

Overall, rhombohedral $B_{13}Te$ is a mechanically robust, hard, and brittle material whose stiffness increases significantly with pressure, accompanied by an enhancement of directional elastic anisotropy. These properties are consistent with the strongly covalent B–B bonding within and between the icosahedral clusters and the anisotropic arrangement of the Te atoms within the interstitial cavities of the boron framework.

## F. Equation of state

To quantify the compression behavior of $B_{13}Te$ under pressure, we fitted the calculated pressure–volume data to the Vinet (universal) equation of state (EOS) [55]:

$$P(V) = 3B_0 \left(\frac{1-\eta}{\eta^2}\right) \exp\left[\frac{3}{2}(B_0' - 1)(1-\eta)\right]$$

where $\eta = (V/V_0)^{1/3}$, $V_0$ is the equilibrium volume at zero pressure, $B_0$ is the zero-pressure bulk modulus, and $B_0'$ is the first derivative of the bulk modulus with respect to pressure ($dB/dP$). The Vinet EOS is particularly well suited for describing the compression behavior of hard, covalently bonded materials over a wide pressure range.

The resulting EOS fit is plotted in Fig. 8. The calculated data points exhibit a smooth, continuous compression curve over the 0–35 GPa range, with no sign of an instability of the $R3m$ structure. The fitted EOS parameters yield an equilibrium cell volume per formula unit of $V_0 = 126.57$ Å$^3$, a zero-pressure bulk modulus of $B_0 = 179$ GPa, and a pressure derivative of $B_0' = 3.69$.

The fitted $B_0$ value from the Vinet EOS agrees to within ~7% with the bulk modulus derived from the elastic constants ($B_V = 192$ GPa), supporting the internal consistency of our computational approach. The high value of $B_0$ reflects the low compressibility of the $B_{13}Te$ framework, which is primarily attributed to the rigid, strongly covalent $B_{12}$ icosahedral building blocks. The value of $B_0' = 3.69$ indicates that the bulk modulus increases steadily with pressure, consistent with the continuous stiffening of the boron framework observed in the stiffness tensor analysis.

The monotonic decrease in volume per formula unit—from 126.57 Å$^3$/f.u. at 0 GPa to 109.04 Å$^3$/f.u. at 35 GPa—corresponds to a total volume reduction of approximately 13.8% over this pressure range. The absence of discontinuities in the $V(P)$ curve is consistent with the dynamical and mechanical stability of rhombohedral $B_{13}Te$ established above.

It should be noted that the bulk modulus of $B_{13}Te$ ($B_0 = 179$ GPa) is markedly higher than that of $B_{12}Se$ [$B_0 = 155(2)$ GPa], as determined from high-pressure X-ray diffraction measurements [28], underscoring the enhanced stiffness and incompressibility of the $B_{13}Te$ framework.

## G. Superconductivity

Given that the electronic states at the Fermi level of $B_{13}Te$ are dominated by B atoms, we further investigated its superconducting properties. Figure 9 shows the phonon spectra, projected phonon DOS, Eliashberg phonon spectral function $\alpha^2F(\omega)/\omega$, and the integrated EPC constant $\lambda(\omega)$ at ambient pressure. The low-frequency phonon modes below 5 THz are mainly related to the vibrations of Te atoms, whereas the higher-frequency modes are primarily associated with the vibrations of B atoms. As can be seen from the integrated EPC constant $\lambda(\omega)$, vibrations of the Te atoms in the range of 0-5 THz account for 11% of the total $\lambda$, while vibrations of the B atoms account for the remaining 89%. The calculated EPC constant $\lambda$ and the logarithmic average phonon frequency $\omega_{\log}$ are 1.0 and 629 K, respectively, with $\lambda$ being close to the value of 1.09 recently obtained by Tang *et al.* [56] for a hypothetical $B_{13}Te$ derived from $B_{13}Se$ by elemental substitution. In the present work, this structure emerges from an unbiased variable-composition search, without any assumed structural prototype. We then estimated the superconducting transition temperature $T_c$ using the Allen–Dynes modified McMillan equation [57],

$$T_c = \frac{\omega_{log}}{1.2} exp\left[-\frac{1.04(1+\lambda)}{\lambda-\mu^*(1+0.62\lambda)}\right]$$

where $\mu^*$ is the Coulomb pseudopotential.

Taking the commonly used values of $\mu^*$ = 0.10 and 0.13, we obtain $T_c$ values of 44 and 38 K, respectively. For $\mu^*$ = 0.13, Tang *et al.* [56] obtained $T_c$ = 43 K with the Allen–Dynes formula and 56 K with anisotropic Migdal–Eliashberg theory. Notably, the predicted $T_c$ of 38–44 K for $B_{13}Te$ at ambient pressure is comparable to the experimental value of 39 K for $MgB_2$ [58]. The combination of high hardness and a relatively high $T_c$ makes $B_{13}Te$ particularly attractive among boron-rich compounds.

## IV. CONCLUSIONS

Using variable-composition evolutionary structure searches combined with first-principles calculations, we have explored the B–Te system at pressures up to 35 GPa and identified two low-enthalpy boron-rich tellurides, rhombohedral ($R3m$) $B_{13}Te$ and orthorhombic ($Cmce$) $B_6Te$, both built of $B_{12}$ icosahedra. Neither phase is thermodynamically stable: at the DFT level, their formation enthalpies relative to elemental boron and tellurium are positive throughout the pressure range studied, increasing from 0.0585 eV/atom at ambient pressure to 0.1371 eV/atom at 35 GPa for $B_{13}Te$, and from 0.1496 to 0.3540 eV/atom for $B_6Te$. $Cmce$ $B_6Te$ is, moreover, dynamically unstable at both ambient pressure and 35 GPa. By contrast, $B_{13}Te$ is dynamically stable and satisfies the mechanical stability criteria over the entire studied pressure range of 0–35 GPa, and is therefore a candidate metastable phase.

In $B_{13}Te$, $B_{12}$ icosahedra are linked by direct B–B bonds and by interstitial B atoms into a rigid three-dimensional framework that hosts the Te atoms, whereas in $B_6Te$ the icosahedra form layers connected by Te atoms. The evolutionary search yields the $R3m$ structure of $B_{13}Te$ without prior structural assumptions. The boron framework governs the properties of $B_{13}Te$. The Vinet equation of state gives $B_0$ = 179 GPa and $B_0'$ = 3.69, the Vickers hardness predicted by the thermodynamic model, the most reliable one for boron-rich solids, is 36 GPa (32–37 GPa for all models considered), and the low fracture toughness (2.2 MPa·m$^{1/2}$) indicates brittle behavior. The stiffness and elastic anisotropy of $B_{13}Te$ increase under compression. Unlike most known boron-rich compounds, it is metallic and remains so up to 35 GPa, with the states at the Fermi level derived mainly from boron. At ambient pressure, vibrations of the boron atoms provide about 89% of the total electron–phonon coupling ($\lambda = 1.0$, $\omega_{\text{log}} = 629$ K), and the estimated $T_c$ is 38–44 K for $\mu^* = 0.13–0.10$.

The combination of high hardness and predicted superconductivity, with a $T_c$ comparable to that of $MgB_2$, makes $B_{13}Te$ a promising candidate for a hard superconductor and an attractive target for synthesis. The present results provide structural, elastic, and vibrational data for identifying $B_{13}Te$ experimentally and extend the family of boron-rich chalcogenides to tellurium.

## ACKNOWLEDGMENTS

V.L.S. thanks Dr. D.O. Poletaev for helpful discussions. This work was supported by the Natural Science Foundation of Hebei Province (Grant No. E2024203045) and the National Natural Science Foundation of China (Grant Nos. 52372261, 52288102).

## DATA AVAILABILITY

The data are available from the authors upon reasonable request.

## CONFLICTS OF INTEREST

The authors declare no conflicts of interest.

## AI USE DISCLOSURE

Claude Opus 5.6 (Anthropic) was used to edit the manuscript for language and to check references. The authors directed this work, reviewed and verified all AI-assisted revisions, and take full responsibility for the content of the paper.

TABLE I. Structure parameters of rhombohedral $B_{13}Te$ and orthorhombic $B_6Te$ at ambient pressure.

| **Parameter** | $\mathbf{B_{13}Te}$ | $\mathbf{B_6Te}$ |
| --- | --- | --- |
| Space group | $R3m$ (No. 160) | $Cmce$ (No. 64) |
| Crystal system | Rhombohedral | Orthorhombic |
| $a$ (Å) | 6.032 | 6.237 |
| $b$ (Å) | 6.032 | 12.483 |
| $c$ (Å) | 12.050 | 8.402 |
| Formula units per cell (Z) | 3 | 8 |
| Cell volume ($Å^3$) | 379.72 | 654.14 |

Atomic coordinates:

| **Phase** | **Atom** | **Wyckoff** | $\boldsymbol{x}$ | $\boldsymbol{y}$ | $\boldsymbol{z}$ |
| --- | --- | --- | --- | --- | --- |
| $\mathbf{B_{13}Te}$ | Te1 | $3a$ | 0.00000 | 0.00000 | 0.57381 |
| | B1 | $3a$ | 0.00000 | 0.00000 | 0.38716 |
| | B2 | $9b$ | 0.20916 | 0.10458 | 0.11794 |
| | B5 | $9b$ | 0.79204 | 0.89602 | 0.88314 |
| | B8 | $9b$ | 0.62496 | 0.81248 | 0.64229 |
| | B11 | $9b$ | 0.33908 | 0.16954 | 0.36250 |
| $\mathbf{B_6Te}$ | Te1 | $8f$ | 0.50000 | 0.82386 | 0.88637 |
| | B1 | $16g$ | 0.72507 | 0.43315 | 0.96996 |
| | B9 | $16g$ | 0.34271 | 0.53802 | 0.82812 |
| | B17 | $8f$ | 0.50000 | 0.62444 | 0.94846 |
| | B21 | $8f$ | 0.50000 | 0.41913 | 0.85429 |

TABLE II. Elastic constants $C_{ij}$ (in GPa) of rhombohedral $B_{13}Te$ at different pressures.

| Pressure | $C_{11}$ | $C_{12}$ | $C_{13}$ | $C_{14}$ | $C_{33}$ | $C_{44}$ | $C_{66}$ |
|---|---|---|---|---|---|---|---|
| 1 atm | 453 | 64 | 72 | −29 | 408 | 179 | 194 |
| 20 GPa | 577 | 106 | 121 | −40 | 514 | 205 | 236 |
| 35 GPa | 662 | 136 | 156 | −47 | 585 | 219 | 263 |

TABLE III. Mechanical properties of rhombohedral $B_{13}Te$ at ambient pressure: Vickers ($H_V$) and Knoop ($H_K$) hardness; bulk modulus ($B$); shear modulus ($G$); Young's modulus ($E$); Poisson's ratio ($\nu$); and fracture toughness ($K_{Ic}$).

| $H_V$ | | | | $H_K$ | $B$ | | $G_V$ | $E_V$ | $\nu_V$ | $K_{Ic}$[c] |
|---|---|---|---|---|---|---|---|---|---|---|
| T[a] | Ch[b] | MO[c] | Ti[d] | LO[e] | $B_0$[a] | $B_V$ | | | | |
| GPa | | | | | | | | | | $MPa·m^{1/2}$ |
| 36 | 37 | 32 | 36 | 26 | 182 | 192 | 184 | 419 | 0.137 | 2.2 |

[a] Thermodynamic model [5]
[b] Chen *et al.* model [51]
[c] Mazhnik-Oganov model [52]
[d] Tian *et al.* model [53]
[e] Lyakhov-Oganov model [54]

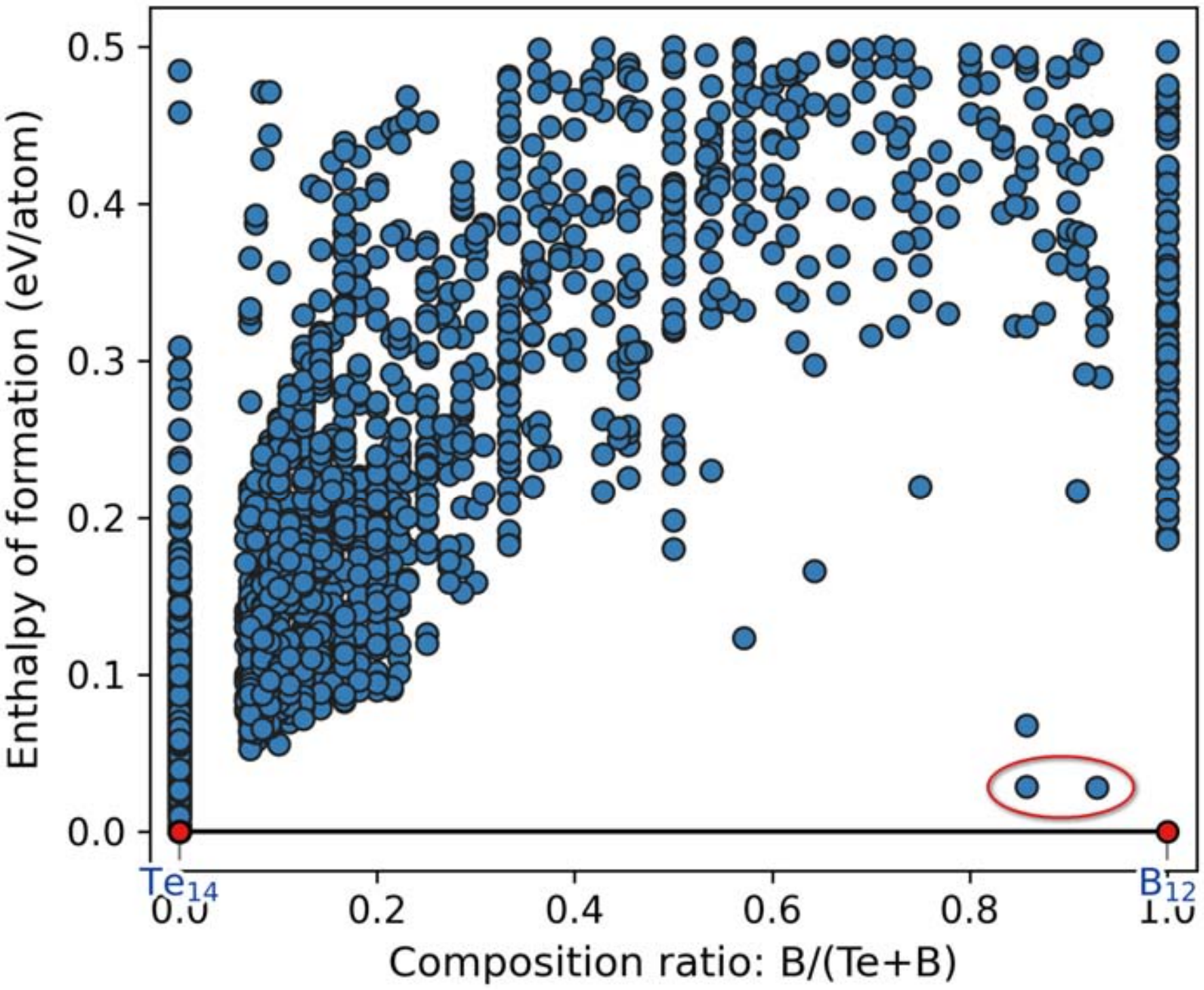

FIG. 1. Convex hull of the B–Te system at ambient pressure obtained with the MatterSim-5m potential. Metastable and thermodynamically stable phases are shown by blue and red circles, respectively. The red oval highlights $B_{13}Te$ and $B_6Te$.

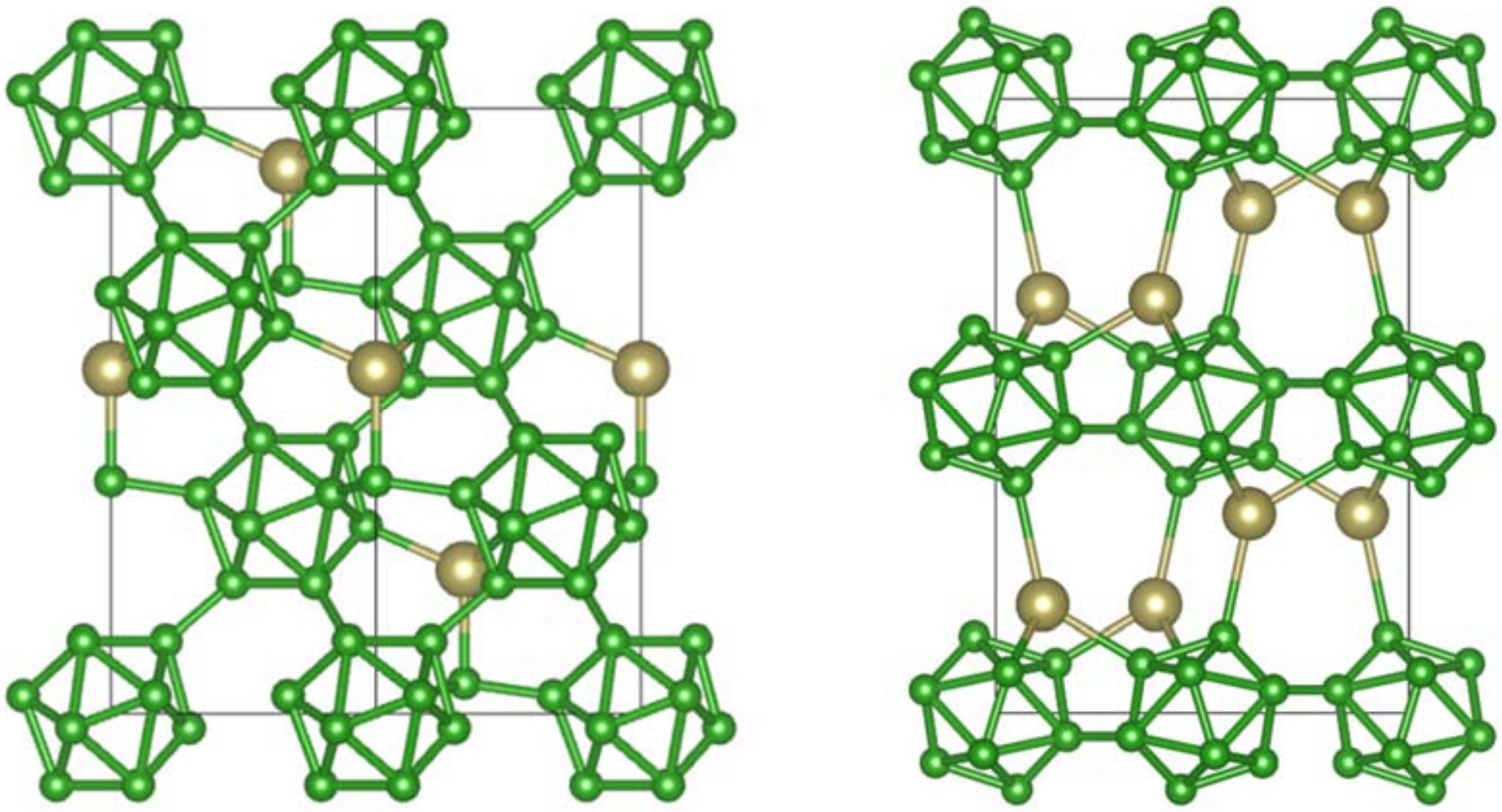

*(a)* (*b*)

FIG. 2. Crystal structures of predicted B–Te phases: (*a*) rhombohedral ($R3m$) $B_{13}Te$ and (*b*) orthorhombic ($Cmce$) $B_6Te$. Green and gold spheres represent B and Te atoms, respectively.

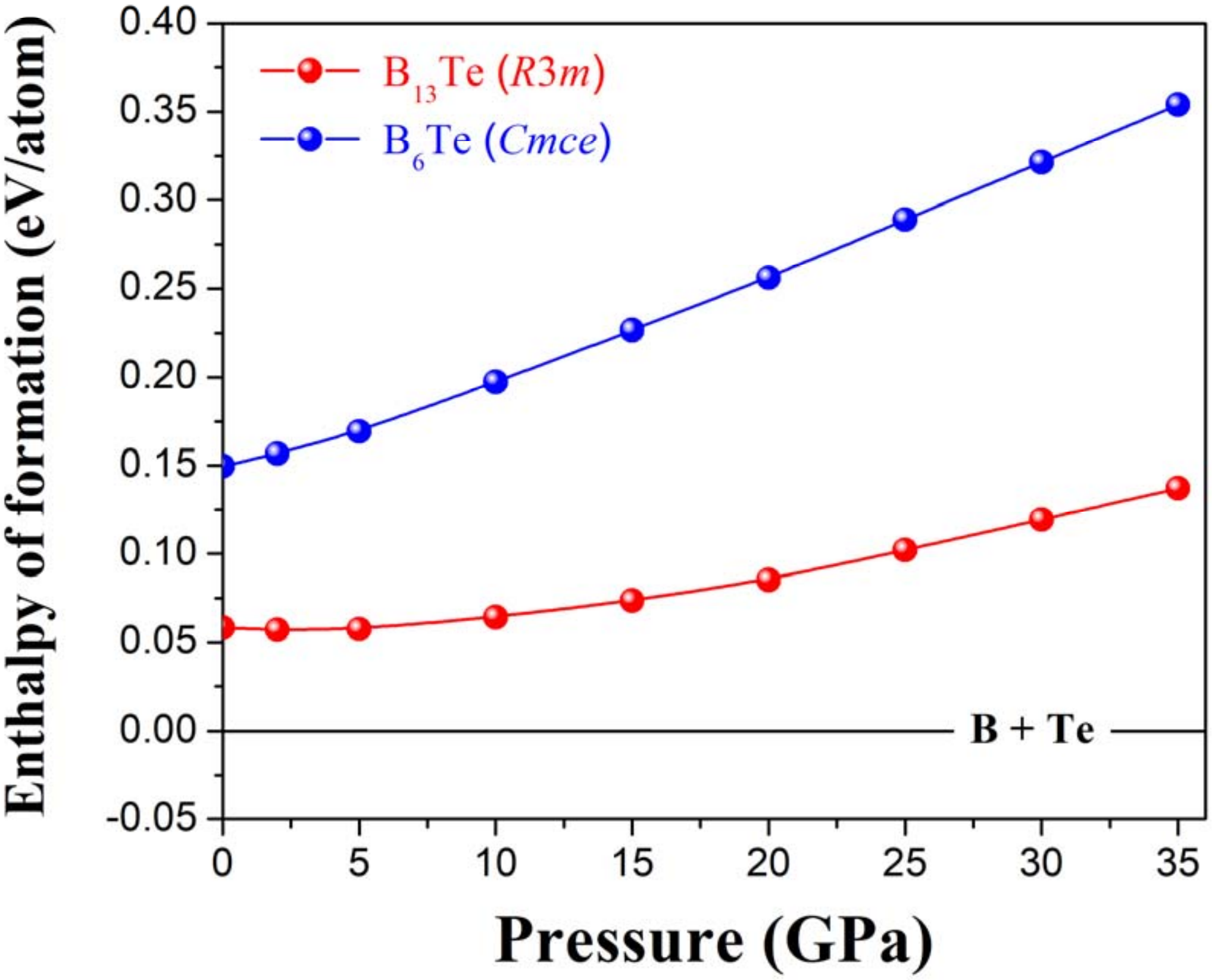

FIG. 3. Enthalpy–pressure diagrams for rhombohedral $B_{13}Te$ and orthorhombic $B_6Te$ relative to elemental boron and tellurium.

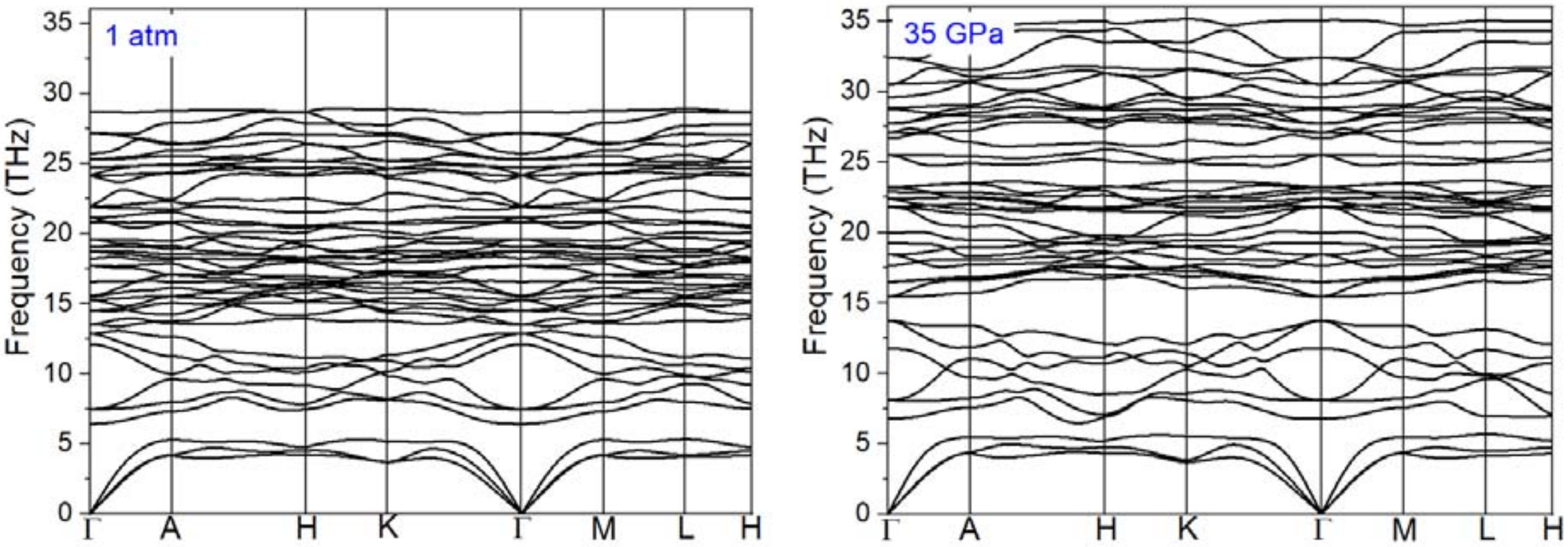

(*a*) (*b*)

FIG. 4. Phonon spectra of rhombohedral ($R3m$) $B_{13}Te$ at (*a*) ambient pressure and (*b*) 35 GPa.

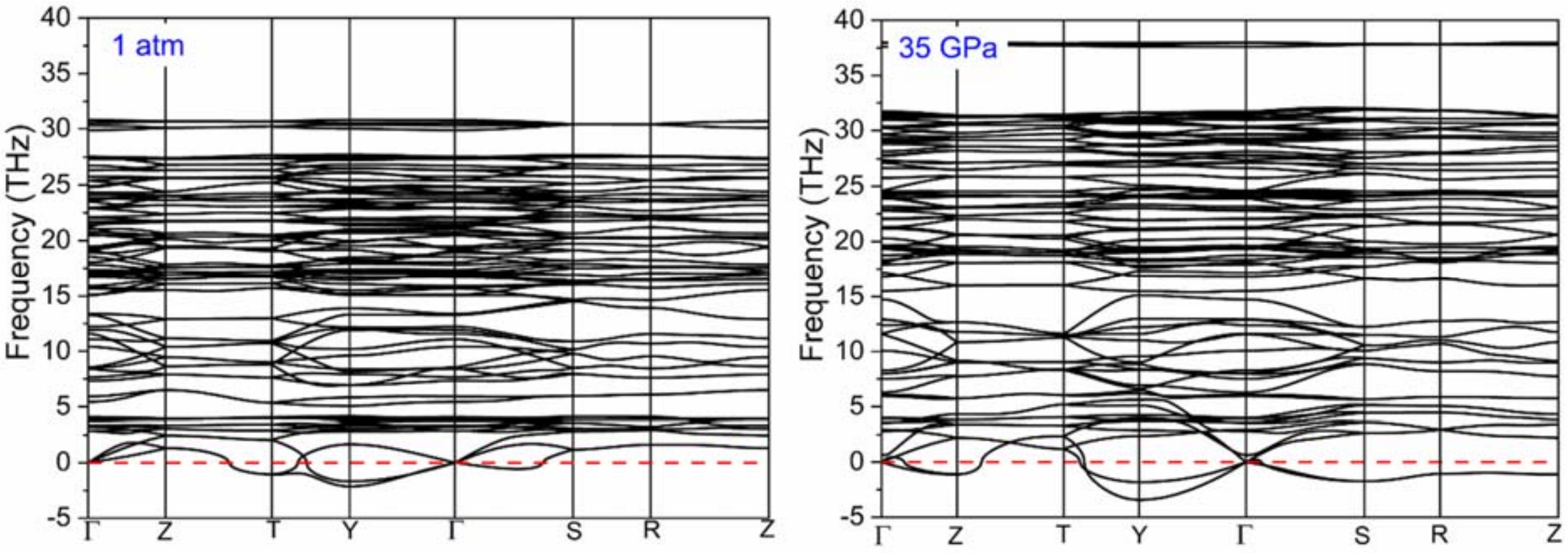

(*a*) (*b*)

FIG. 5. Phonon spectra of orthorhombic (*Cmce*) $B_6Te$ at (*a*) ambient pressure and (*b*) 35 GPa.

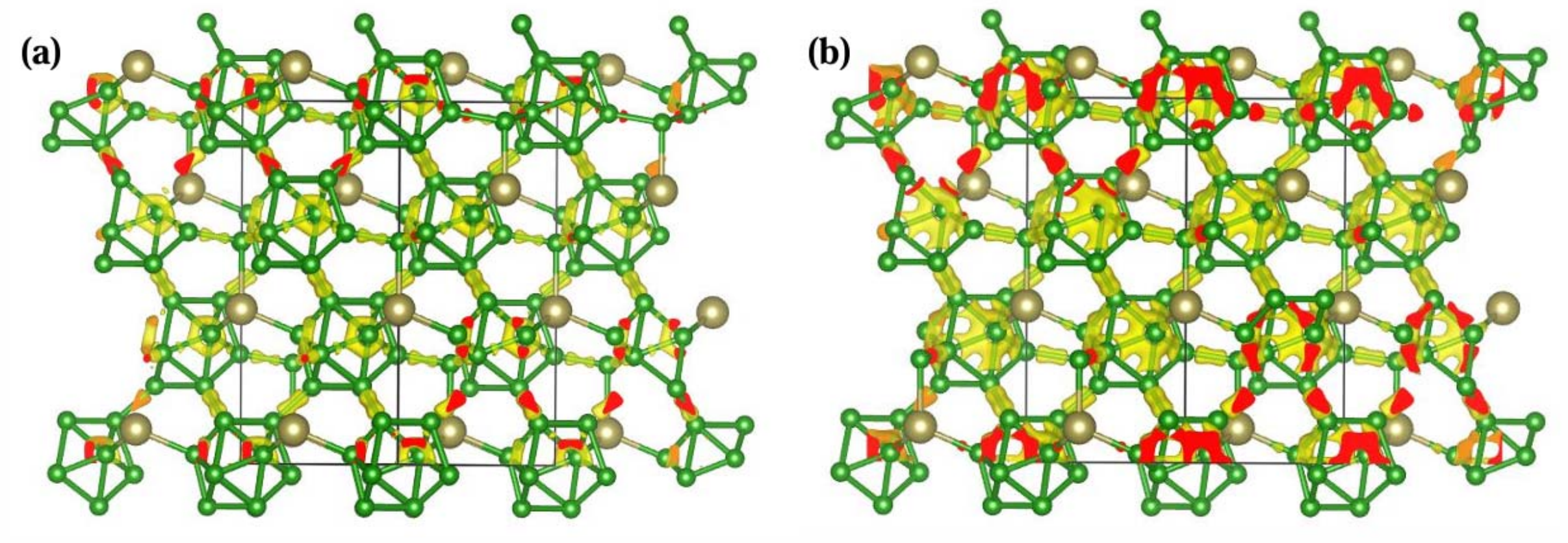

FIG. 6. Total charge density of rhombohedral ($R3m$) $B_{13}Te$ at (*a*) ambient pressure and (*b*) 20 GPa, plotted using the same isosurface value of 0.12 $e/\text{bohr}^3$. Green and gold spheres represent B and Te atoms, respectively.

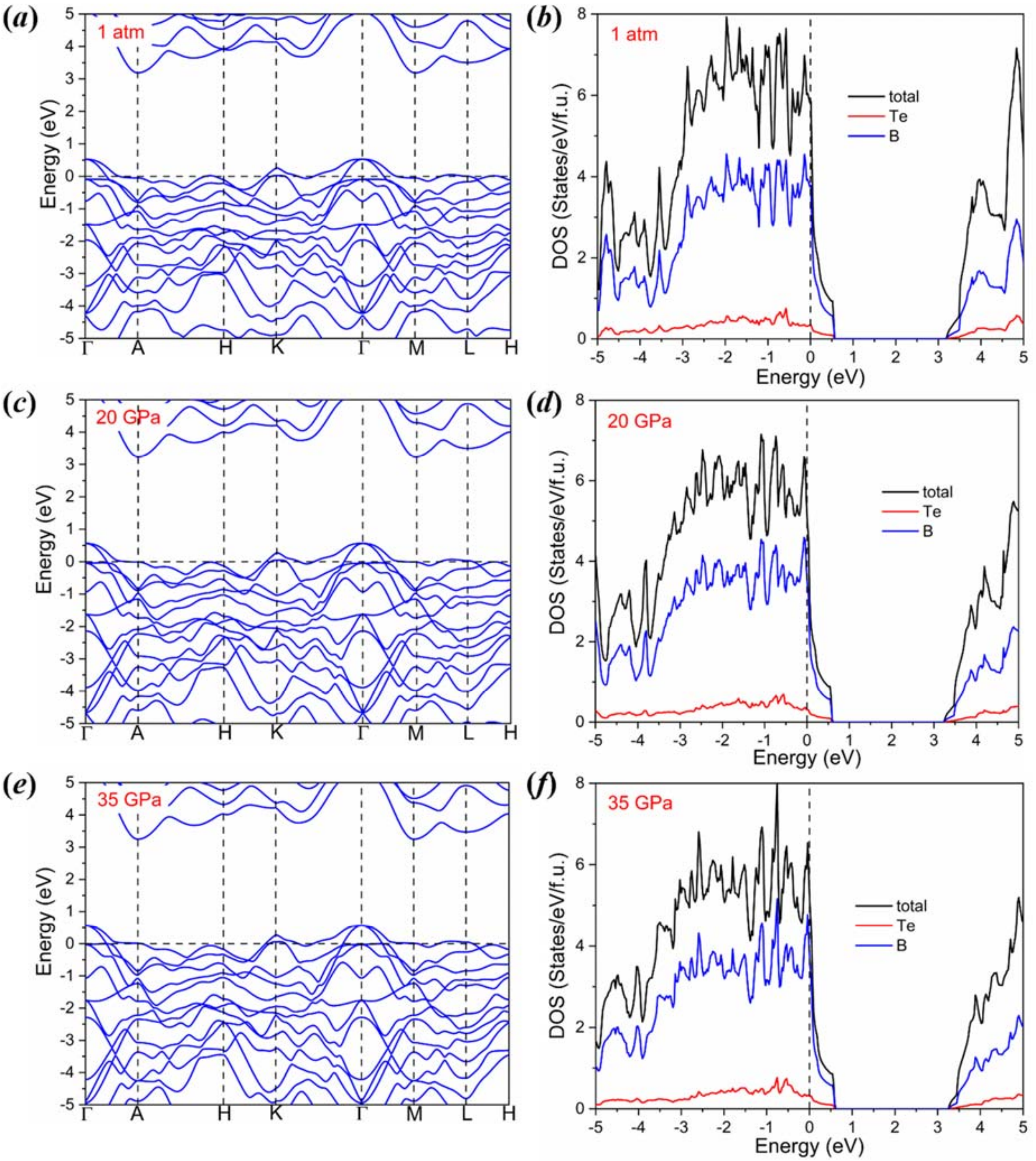

FIG. 7. Calculated electronic band structure and density of states of rhombohedral ($R3m$) $B_{13}Te$ at (*a*, *b*) ambient pressure, (*c*, *d*) 20 GPa, and (*e*, *f*) 35 GPa using the Perdew–Burke–Ernzerhof functional.

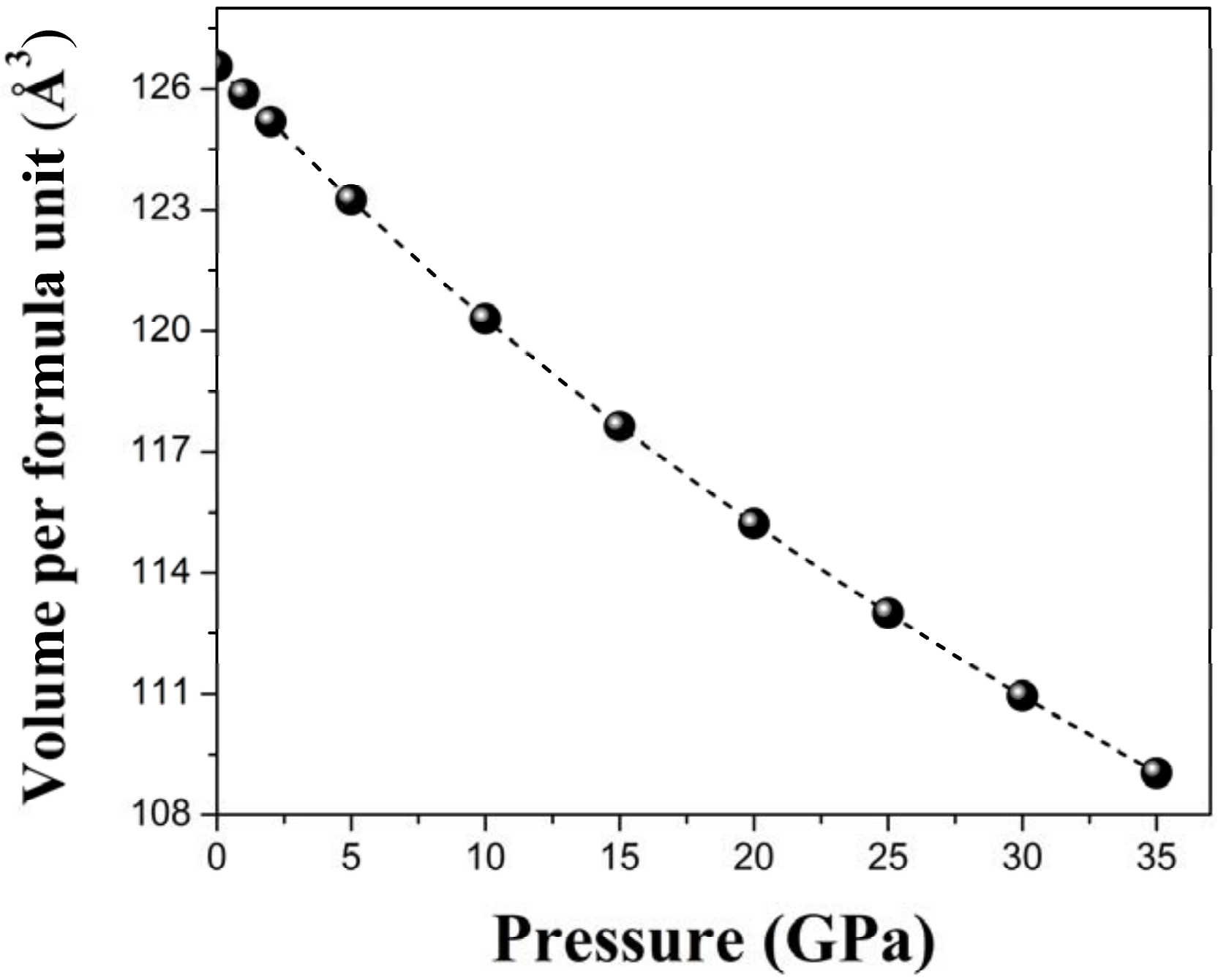

FIG. 8. Volume per formula unit of rhombohedral ($R3m$) $B_{13}Te$ as a function of pressure up to 35 GPa. The black spheres represent the calculated data points, and the dashed curve denotes the fit to the Vinet equation of state.

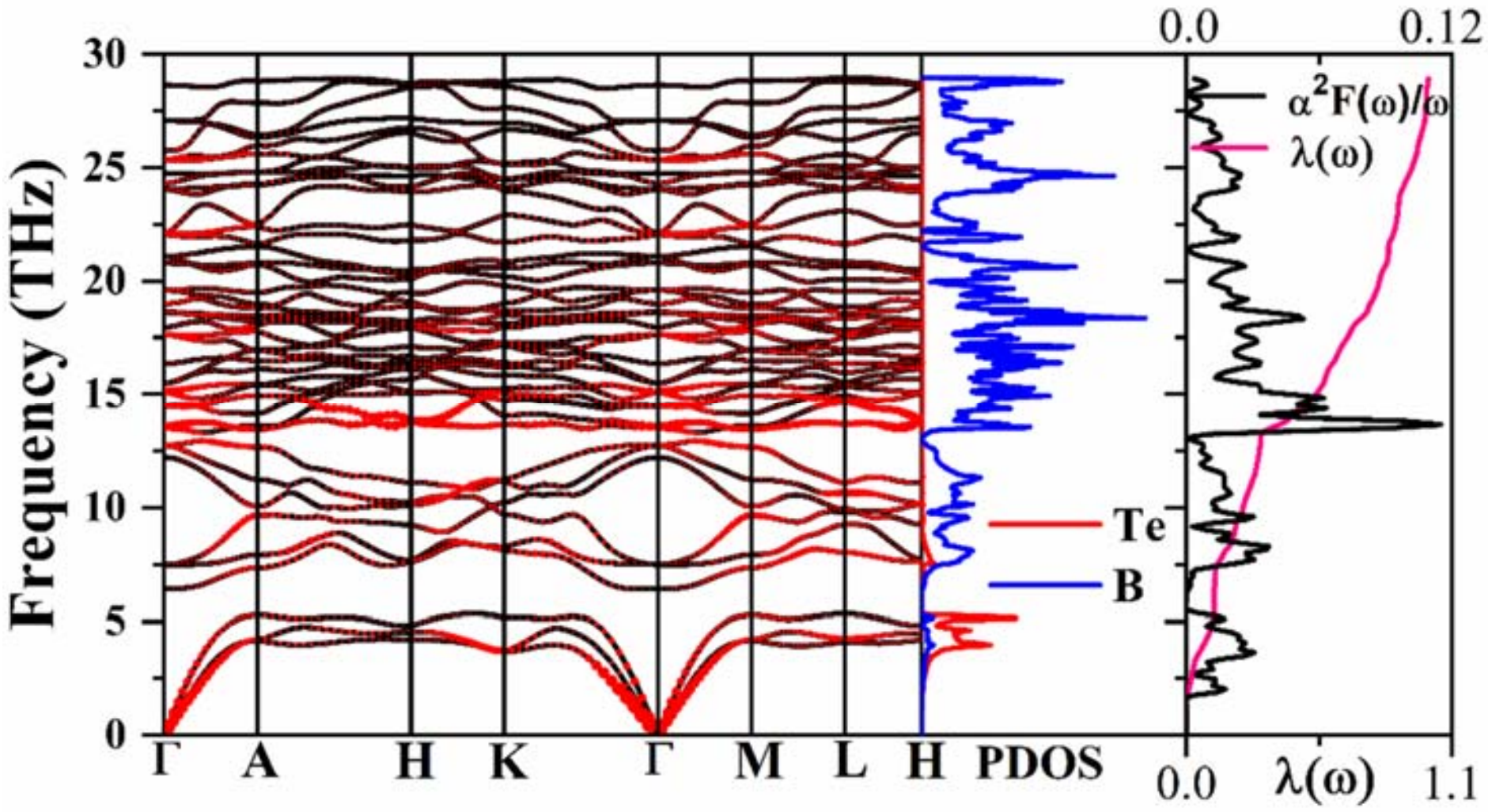

FIG. 9. Calculated phonon dispersion curves (the area of the red circles is proportional to the electron–phonon coupling strength), projected phonon density of states, Eliashberg phonon spectral function $\alpha^2F(\omega)/\omega$ and its integral $\lambda(\omega)$ for $R3m$ $B_{13}Te$ at ambient pressure.